\documentclass[11pt]{article}

\usepackage[T1]{fontenc}
\usepackage[utf8]{inputenc}
\usepackage[a4paper,margin=2.5cm]{geometry}
\usepackage{amsmath,amssymb}
\usepackage{graphicx}
\usepackage{xcolor}
\usepackage{setspace}
\usepackage{authblk}
\usepackage[numbers,super,sort&compress]{natbib}
\usepackage{xr-hyper}
\usepackage[colorlinks=true,allcolors=blue]{hyperref}
\title{\textit{Elastic and plastic limits of inertialess turbulence} }

\author[1]{Raisa E. Achiriloaie}
\author[1]{Doug Jerolmack}
\author[2]{Becca Thomases}
\author[1,*]{Paulo E. Arratia}

\affil[1]{Department of Mechanical Engineering and Applied Mechanics, University of Pennsylvania, Philadelphia, PA 19104, USA}
\affil[2]{Department of Mathematics, Smith College, Northampton, Massachusetts 01063, USA}
\affil[*]{Corresponding author: parratia@engineering.upenn.edu}

\date{}

\begin{document}

\maketitle

\begin{abstract}
Turbulent flow states require nonlinearities to sustain them. Here, we show that yield-stress fluids can drive a turbulent state in the absence of inertia due to the yielding transition itself. We report the experimental observation of elasto-plastic turbulent flow state, using velocimetry of a model yield-stress fluid flowing past a cylinder at vanishing Reynolds number. We find aperiodic velocity fluctuations whose amplitude varies non-monotonically with plasticity, with broadband spectra and bimodal, positively skewed statistics. The fluctuations are organized by the size of an intermittent unyielded region, onto which data from all flow conditions and histories collapse as a single power law, even though that region itself retains a memory of flow history over minutes. In a natural clay suspension, comparable fluctuations persist even though fluid elasticity is negligible. In this limit, termed plastic turbulence, the yielding of an elastic solid sustains the flow on its own. These results place elasto-plastic turbulence within a family of inertialess turbulent states, ordered by which material nonlinearity drives them.
\end{abstract}

\newpage

Over a century ago, E. C. Bingham found that kaolin clay suspensions flow only once a critical pressure was applied \cite{bingham1917investigation}. This threshold was related to Maxwell's limit of perfect elasticity, the stress beyond which a material is irreversibly deformed. Early models built on that threshold set the material elasticity aside; rigid below the yield stress and liquid-like above it \cite{bingham1917investigation,Herschel1926,bingham1922fluidity}. This idealization remains the basis for how we describe yield-stress fluids, a material ubiquitous in nature and technology, from biological fluids and foodstuffs to cosmetics, cement, and geophysical flows \cite{embedded3dprint_rev, Ewoldt_ARFM, pradeep2024origins, kostynick_rheology_2022, frigaard2019simple}. Real yield-stress fluids, however, rarely behave so simply; their spatio-temporal dynamics are governed by viscosity, elasticity, and plasticity acting together, with both the solid- and liquid-like states carrying elastic characteristics \cite{SARAMITO20071, SimonRogers_PRL2021, Coussot_PRL2019, Rosti_Izbassarov_Tammisola_Hormozi_Brandt_2018}. Below yielding, the material deforms and stores energy rather than remaining rigid; above yielding, it flows like a viscoelastic fluid. These are the so-called elasto-viscoplastic (EVP) fluids, whose flow behavior and constitutive description have received sustained attention \cite{coussot2007rheophysics, saramito2016complex, ovarlez2013existence, Rosti_Nature, abdelgawad2024Nexus}, with studies reaching back to the early twentieth century \cite{schwedoff1900rigidite, oldroyd1947rational}.

Yield-stress fluids possess a distinct source of nonlinearity, namely, the yielding transition. During this process, the material switches between solid- and liquid-like response. It is now recognized that similar material nonlinearities can drive turbulent-like flows in other complex fluids. In dilute polymer solutions, for example, the nonlinear coupling between polymer stress and velocity gradients produces elastic turbulence at vanishing Reynolds number \cite{groissmansteinberg, lpan2013,Datta_VE_2022}. In active suspensions of swimming microorganisms or molecular motors, the constituents generate the stresses themselves; this active stress destabilizes the quiescent state, and its coupling to orientational order sustains chaotic motion with no external driving at all \cite{Cisneros_PRE_2011,Wensink_PNAS_2012,Alert_Review_2022}. Recent numerical simulations predict that the yielding nonlinearity, acting together with elastic stress, sustains an analogous state in yield-stress fluids, termed elasto-plastic (EP) turbulence \cite{abdullah2026emergence}. Together these examples show that inertia is not a necessary ingredient of turbulence; nonlinearities arising from the material itself are sufficient \cite{larson2000turbulence}. 

For EVP fluids in particular, the consequences of this yielding nonlinearity have been explored mostly in numerical simulations. At high Reynolds numbers ($Re$), plasticity reshapes turbulent fluctuations rather than producing them~\cite{Rosti_Nature, Rosti_Izbassarov_Tammisola_Hormozi_Brandt_2018, Izbassarov_Rosti_Brandt_Tammisola_2021}. At low $Re$ (no inertia), by contrast, the instability comes from the material's nonlinear behavior. Numerical simulations of EVP fluids show that the unyielded fraction induces instabilities absent in the purely viscoelastic fluid, with velocity fluctuations peaking at intermediate plasticity \cite{dzanic2025plastically, Jamming2025}. Linear stability analysis shows that inertialess EVP flows are destabilized by the yield stress itself in both channel and circular Couette geometries, saturating into spatio-temporally complex states whenever the base flow contains regions of low shear rate \cite{shemilt2026poiseuille,shemilt2026couette}. Recent simulations of inertialess shear flow using the Saramito model predict a new chaotic state, termed elasto-plastic turbulence (EPT), in which velocity and stress fluctuations span a broad range of spatial and temporal scales \cite{abdullah2026emergence}. This state is characterized by bimodal velocity statistics, a fluctuation amplitude that varies non-monotonically with the level of plasticity, and dynamics driven by the intermittent growth and collapse of unyielded regions. Counterintuitively, the strongest fluctuations and the largest unyielded fraction occur together, indicating that the unyielded material drives rather than damps the dynamics. These predictions, and the stability of EVP flows more generally, have yet to be tested in experiments.

Here, we report the experimental observation of elasto-plastic turbulence at vanishing inertia ($Re \lesssim 10^{-5}$). Experiments are performed using velocimetry and EVP fluids flowing around a cylinder in a microchannel. We find aperiodic velocity fluctuations in the cylinder wake whose amplitude varies non-monotonically with the level of plasticity, along with bimodal statistics and broadband spectra. These dynamical features were recently predicted by simulations \cite{abdullah2026emergence}. The fluctuation amplitude follows a power law in the size of an intermittent unyielded region ahead of the cylinder; data from all flow histories collapse onto a single master curve, even though the unyielded fraction itself retains a memory of flow history over minutes. We then examine a natural clay suspension, in which the yielded phase has negligible measurable elasticity ($Wi \ll 1$) while the unyielded phase retains an elastic response. Surprisingly, we find comparable non-periodic velocity fluctuations, but with the opposite dependence on the unyielded fraction. A minimal constitutive model captures this reversal, suggesting that the two materials access different regimes of the same underlying instability, depending on the relative importance of elasticity in the yielded phase. These results point to the role for yielding and solid-phase elasticity in sustaining inertialess fluctuations, and place elasto-plastic turbulence within the broader family of turbulent states driven by material nonlinearities rather than inertia.

\section*{Elasto-Plastic Flow Structures}

\begin{figure}[h]
    \centering
    \includegraphics[width=0.85\linewidth]{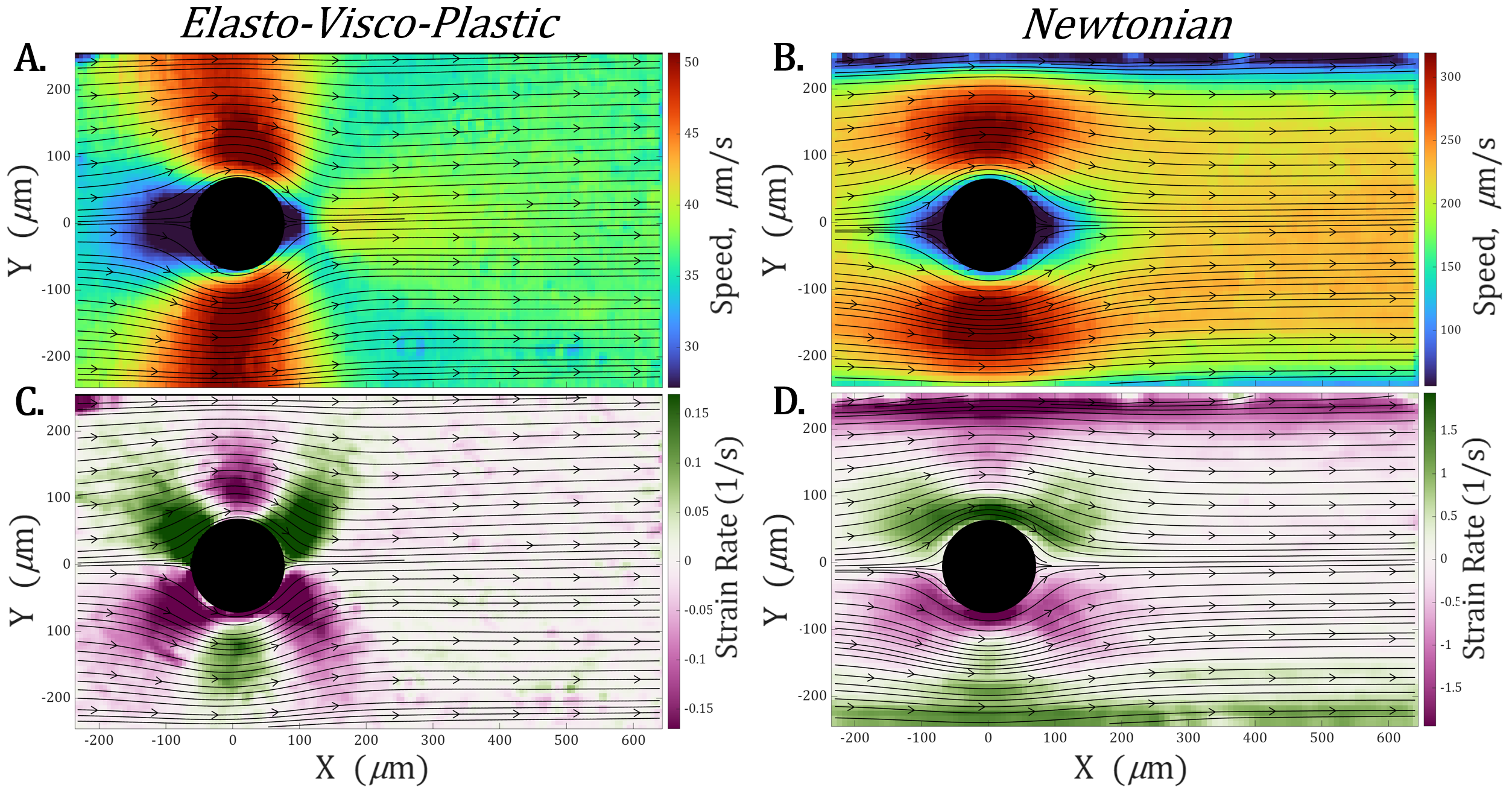}
    \caption{Structure of EVP base flow around a cylinder. Temporal average speed heatmap and flow streamlines for A) EVP fluid $(Bi = 2.2, Wi = 0.1, Re =1\times 10^{-6})$ and B) Newtonian fluid $(Re = 2.8 \times 10^{-5})$. C) and D) Shear rate fields and streamlines corresponding to base flows for each condition.  Cylinder diameter $D = 125\mu m$, total channel width is $500 \mu m$. }
    \label{fig:figure1}
\end{figure}

We begin by investigating the flow of a model EVP fluid ($0.15\%$ w/w neutralized Carbopol solution) around a cylinder using a straight microfluidic channel (height of $100 \ \mu m$, width of $500\  \mu m$). A single cylinder (diameter $D = 125\  \mu m$) is located in the channel center at $150D$ from the inlet. A syringe pump is used to drive a constant mass flow rate, and the flow is characterized using particle velocimetry techniques. See \textit{Methods} for further details. The Carbopol solution is characterized using a stress-controlled rheometer (TA Instrument DHR-3, see SI). We find a yield stress ($\sigma_y$) of 3.66 Pa as well as significant elasticity both below yield (high elastic modulus in the linear oscillatory regime) and above yield (significant first normal stress difference, $N_1$); the fluid is weakly shear-thinning, with viscosity ranging from 1 to 10 Pa$\cdot$s across our experimental range (SI Figure 1). Due to the small length scales and high fluid viscosity, the flow Reynolds number ($Re$) is well below unity where nonlinear inertial forces are negligible; here $Re = \rho UD/\mu \sim \mathcal{O}(10^{-5})$, where $U$ the fluid speed, $D$ is the cylinder diameter,  $\rho$ and $\mu$ are the fluid density and viscosity, respectively. We also define the Weissenberg ($Wi=N_1/\sigma$) and Bingham ($Bi=\sigma/\sigma_y$) numbers. The former characterizes the degree of nonlinearity arising from fluid elastic stresses, where $N_1$ is the fluid first normal stress difference and $\sigma$ is the shear-stress, while the latter characterizes the ratio of shear-stress ($\sigma$) to the yield stress ($\sigma_y$). For all experiments with Carbopol samples, $(Wi, Bi) = (6 \times 10^{-2} - 1.4,\ 1.9 - 6.1)$. 

The flow structure produced by the EVP fluid (Carbopol, $Bi=2.2$, $Wi= 0.1$) relative to the Newtonian (Glycerol, $\mu \approx 100$ mPa$\cdot$s) base case is characterized using particle velocimetry methods \cite{boyang2017velocimetry}. Figure \ref{fig:figure1} shows a time-averaged ($\approx 100$ s) velocity field revealing a fore-aft asymmetry in the EVP fluid sample (Fig. \ref{fig:figure1}a) that is not observed in the low $Re$ Newtonian (glycerol) control (Fig. \ref{fig:figure1}b). This asymmetry is characterized by a large stagnation zone before the cylinder, followed by a velocity overshoot in the wake. Similar structures have been reported in other EVP flows around obstacles~\cite{doletgraner-foam2Daroundcyl,cheddadi-foam2Daroundcyl} and as ``negative wakes'' around falling spheres in clay suspensions \cite{negwakeslaponite}, whereas inelastic yield-stress models (e.g., Bingham and Herschel-Bulkley) remain symmetric, although stagnation zones can develop \cite{vpflow-infmed,vpflow-pp}. This indicates that elasticity is required to break the symmetry. We note that over the shear rates relevant to these experiments, $Wi=N_1/\sigma \approx 1$, which indicates that elastic stress accumulates as fast as it relaxes, so deformation acquired upstream of the cylinder persists into the wake. 

The shear-rate fields differ as well. In the EVP fluid, we observe that shear localizes into oblique bands emanating from the cylinder, with the sign alternating between adjacent bands and little contribution from the walls (Fig.~\ref{fig:figure1}c). In both the Newtonian (Fig.~\ref{fig:figure1}d) and viscoelastic fluids, by contrast, shear remains confined to the cylinder's mid-section and to the walls (SI Fig. 5). The near absence of wall shear in the EVP fluid indicates that the deformation field is set by the cylinder rather than by the channel. We note that this shear structure is robust since the bands persist over the full range of $Bi$ examined (SI Fig. 5). A feature of the shear-rate fields is that the bands lie along the directions of maximum shear stress, reminiscent of the plastic characteristics, or slip lines, that organize ideal-plastic flow around obstacles \cite{tokpavi2008cylinder,Balmforth_ARFM}. The analogy is only qualitative since our experiments are not in that limit, but it indicates that the organization of the base flow is plastic in origin.

Taken together, the results shown in Figure~\ref{fig:figure1} reveal two distinct features. The fore-aft asymmetry is absent in inelastic yield-stress models and therefore requires elasticity; the localization of shear into oblique bands is absent in both Newtonian and viscoelastic fluids and therefore requires plasticity. Crucially, these results show that the base flow is organized by both elasticity and plasticity before the development of flow fluctuations. 

\begin{figure}[t!] 
    \centering
    \includegraphics[width=0.85\linewidth]{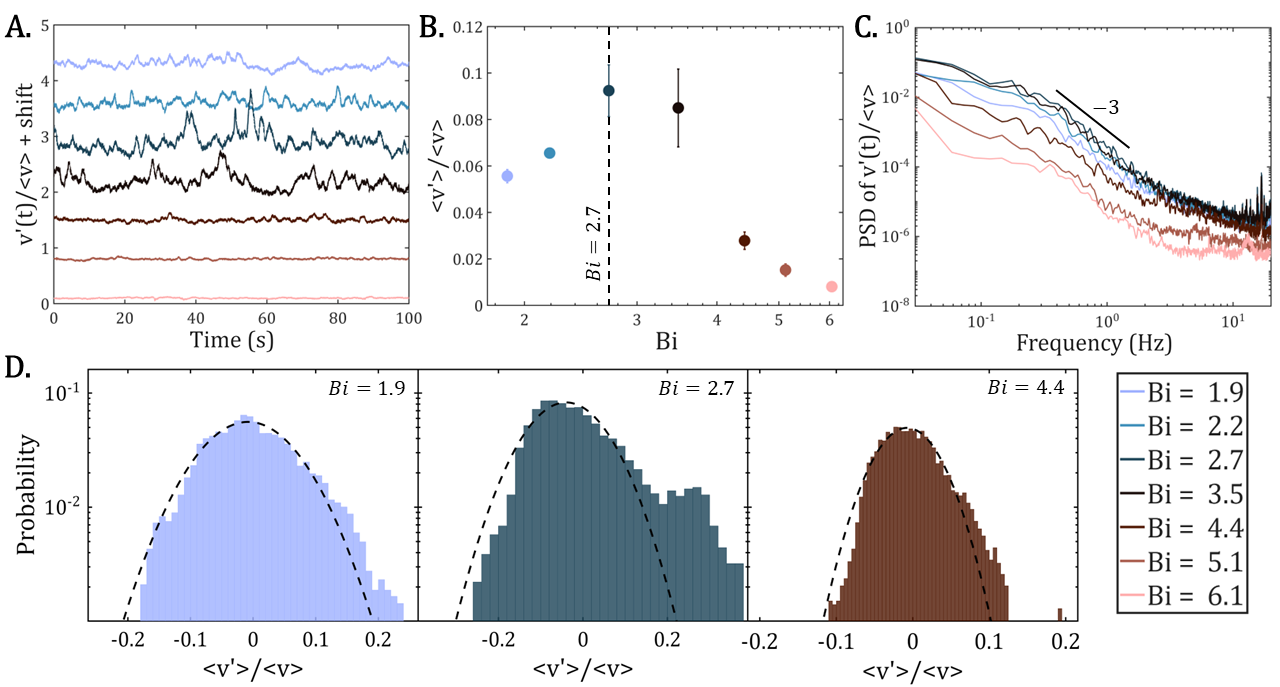}
    \caption{Features of Elasto-Plastic Turbulence. All color scales indicate $Bi$ as in lower right legend. A. Example velocity fluctuation signals measured in the cylinder wake, normalized by average velocity and shifted in $y$ for visualization. B. Relative fluctuation size vs. Bi. Error bars are standard error over four trials. C. Temporal spectra of normalized velocity fluctuations, averaged over four trials. D. Sample velocity fluctuation distributions from data in A. Dashed lines show fits to Gaussian distributions. }
    \label{fig:figure2}
\end{figure}

\section*{Signatures of elasto-plastic turbulence}

We now turn our attention to the temporal dynamics of the flow by examining the fluctuations of the velocity field downstream in the cylinder wake. Recent simulations of an EVP fluid in shear flows predict the emergence of velocity fluctuations as well as bi-modal velocity distributions at the onset of EP turbulence \cite{abdullah2026emergence}. Figure \ref{fig:figure2}a shows the normalized velocity fluctuation, $v'(t)/\langle v\rangle$ as a function of time, where $v(t)$ is the velocity measured $4D$ downstream from the cylinder, $\langle v \rangle$ is its time average over a record of duration $\Delta t$, and $v'(t) = v(t) - \langle v \rangle$. We find velocity fluctuations that initially increase as the $Bi$ is increased; no velocity fluctuations are found in Newtonian fluids \cite{boyangpressure}. As the $Bi$ is increased further the velocity fluctuations dampen back to $<1\%$ . Figure \ref{fig:figure2}b shows that the relative size of the fluctuations is non-monotonic with respect to $Bi$, reaching a peak around $Bi \approx 2.7$; here $\langle v' \rangle/\langle v \rangle $ is the average size of the fluctuations (mean of absolute distance from mean) normalized by the mean flow speed. These fluctuations excite a broad range of temporal modes in the flow, as shown by the corresponding spectra in Fig. \ref{fig:figure2}c. As $Bi$ approaches the strongest fluctuation,  (darkest curves), the spectra develop a distinct power-law regime, decaying with exponent  $-3$ at intermediate frequencies. At the same $Bi$, the distribution of velocity fluctuations about the mean becomes bimodal and positively skewed (Fig.  \ref{fig:figure2}d). We find that both positive skewness and bimodality of velocity distributions peak about $Bi \approx 2.7$; further quantification can be found SI Figure 6. These three features, namely (i) the non-monotonic fluctuation amplitude, (ii) the bimodal velocity statistics, and (iii) the broadband power-law spectra, are the signatures predicted for the elasto-plastic turbulent state in simulations of inertialess two-dimensional shear flow \cite{abdullah2026emergence}. Here, we recover all three in flow past a cylinder in a channel, a flow geometry quite different from the simulated flow, suggesting that the phenomenon may be general.

\begin{figure}[h]
    \centering
    \includegraphics[width=0.8\linewidth]{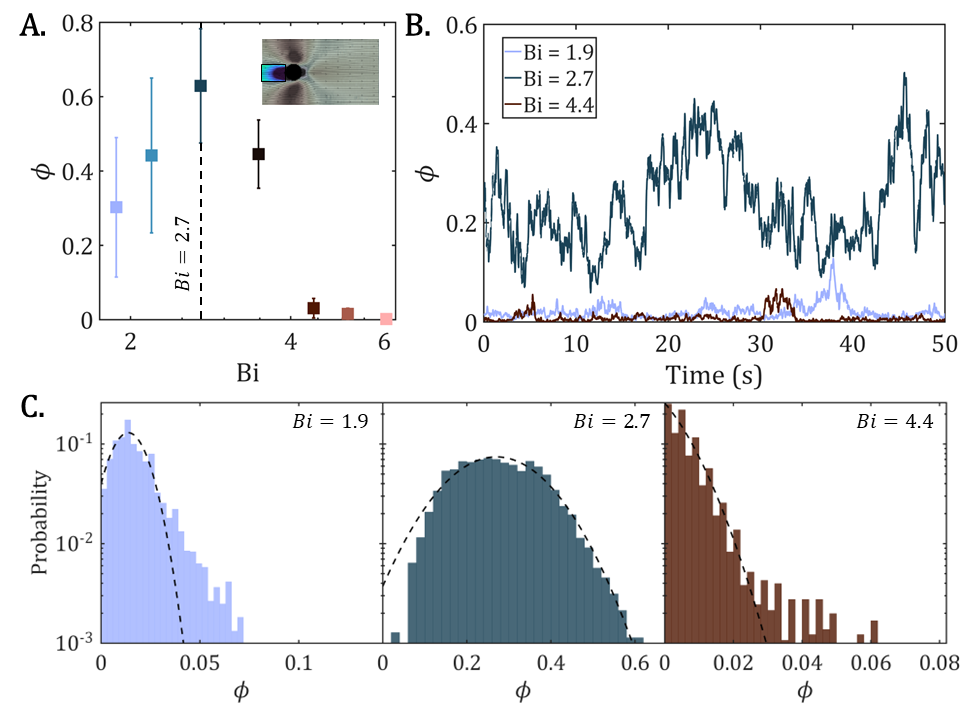}
    \caption{Intermittent yielding drives elasto-plastic turbulence. A. Area fraction of unyielded region in front of cylinder. Insets indicates region of interest in flow used for measurement. Error bars are standard error over four trials. B. Example temporal signals of $\phi$ show significant fluctuation and intermittency across $Bi$. C. Probability distributions of $\phi$ corresponding to data in B. Dashed lines show fits to Gaussian distributions. }
    \label{fig:figure3}
\end{figure}

An important question is whether the observed fluctuations are due to fluid elasticity. Our analysis indicates that they are not of purely elastic origin since the data shown here ($Wi = 0.06$--$1.4$) is below the threshold for purely elastic instability in flow around a single cylinder for the same geometry \cite{boyangupstream, lpan2013}. In addition, the statistics differ in kind. For example, velocity fluctuations in the viscoelastic wake skew negatively, reflecting the rare bursting release of stored elastic energy \cite{boyangupstream}, whereas in the EVP fluid case the skewness is robustly positive. We also do not observe the unsteady three-dimensional vortex upstream of the cylinder that drives the wake dynamics in the viscoelastic case \cite{boyangupstream}. The EVP shear-flow simulation \cite{abdullah2026emergence} found that the EP turbulent flow state correlates with intermittent unyielded regions, which store and release elastic energy as soft solids embedded in the surrounding (yielded) flow. To test this, we track the stagnation zone ahead of the cylinder and measure the area fraction $\phi$ of near-zero velocity as a function of time (Fig.~\ref{fig:figure3}a). As in the simulations, $\phi$ varies non-monotonically with $Bi$, and its peak coincides with the peak in velocity fluctuations at $Bi \approx 2.7$   (Fig.~\ref{fig:figure3}a).

Figure~\ref{fig:figure3}b shows the time signal of the unyielded area fraction $\phi(t)$ at three Bingham numbers, (i) below the peak in $\phi$ ($Bi = 1.9$, light blue), (ii) at the peak ($Bi = 2.7$, dark blue), and (iii) above it, where the unyielded region has nearly vanished ($Bi = 4.4$, red). The signals are intermittent in all three cases, but the character of the intermittency differs. We find that at $Bi = 2.7$, $\phi$ remains nonzero at all times while fluctuating strongly about its mean (Fig \ref{fig:figure3}b), with some bimodality about the mean (Fig.~\ref{fig:figure3}c). At $Bi = 4.4$, $\phi$ sits near zero, interrupted by brief, sharp excursions to small values that are quickly swept downstream. At $Bi = 1.9$, $\phi$ hovers near a low value and evolves more gradually, growing and decaying over longer times. It is not intuitive that $\phi$ should be non-monotonic with respect to $Bi$; one would expect the unyielded fraction to be largest closest to yield and to shrink monotonically toward zero as the applied stress is raised. Instead, our results show that $\phi$ is suppressed at $Bi = 1.9$ and maximal at $Bi = 2.7$. This is the same condition at which the velocity fluctuations peak. The observation that the largest unyielded fraction correlates with the strongest fluctuations points to the feedback between plasticity and elasticity that drives elasto-plastic (EP) turbulence.

\begin{figure}[t]
    \centering
    \includegraphics[width=1\linewidth]{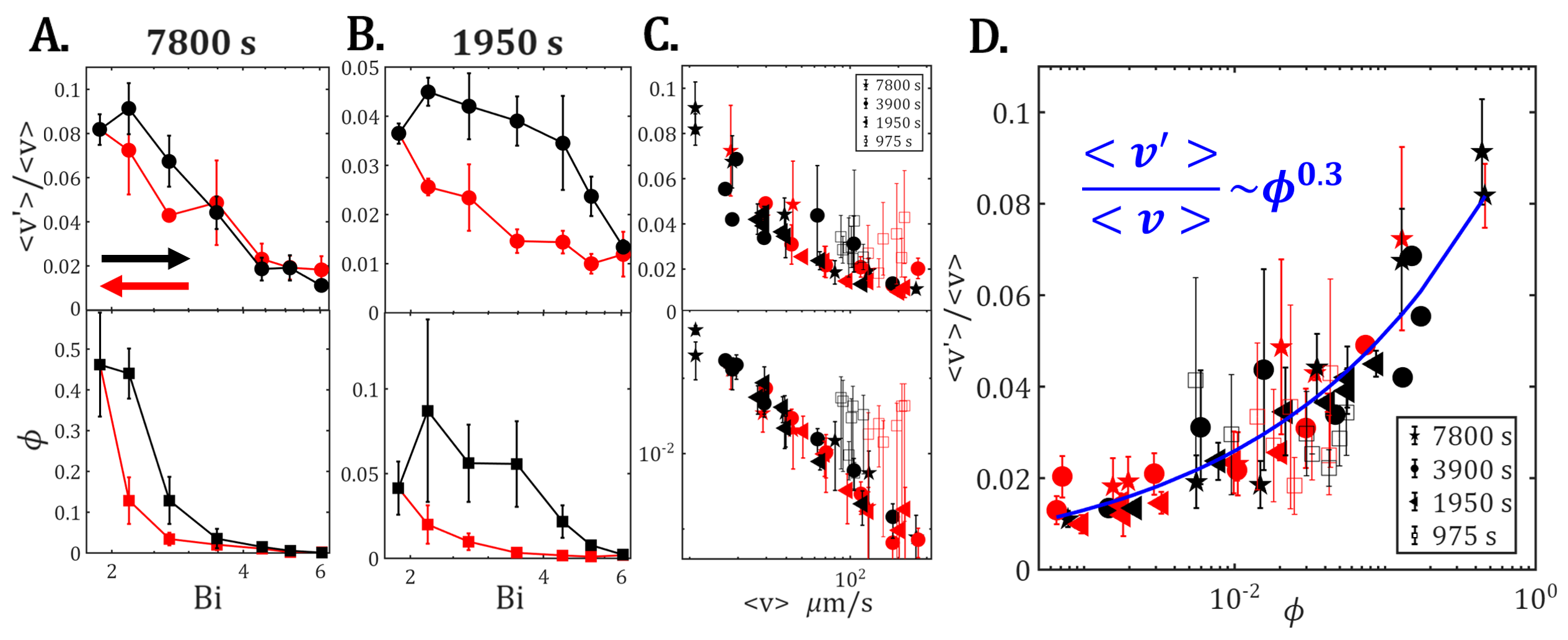}
    \caption{Decoupling dynamical instability from flow history. All data presented are from flow rate loops beginning from high and sweeping to low flowrate (red), then subsequently low to high flowrate (black), with variable total loop times. A-C, top row: relative velocity fluctuation size; bottom row: unyielded fraction $\phi$. A. Loop of velocity fluctuations and $\phi$ acquired quasi-statically with total time $7800s$. B. Unsteady sweeps as in A ($\frac{1}{4}$ steady-state timescale). C. Plotting velocity fluctuations and $\phi$ against measured average velocity of the flow shows that the loops collapse onto the same curves until the fastest loop (975 s). D. Plotting velocity fluctuations against $\phi$ across all conditions, loops collapse onto single curve, with more overlap from 975s loop. Blue line shows power-law fit to data. Error bars are standard error over 2-5 trials; $\phi$ and $<v'>/<v>$ are measurements from independent experiments. }
    \label{fig:figure4}
\end{figure}

\section*{Role of flow history}

A common feature of EVP fluids is that their rheology can depend on flow history, which is an effect not captured by the Saramito model \cite{SARAMITO20071}. The measurements presented in Figs.~\ref{fig:figure1}, \ref{fig:figure2}, and \ref{fig:figure3} use Carbopol, which displays gel-like yield-stress behavior and recovers much (80--100\%) of its accumulated strain upon removal of stress, independently of rest time (See SI Fig. 3). Thus, our sample is not expected to show thixotropic behavior \cite{larson2019}. Yet, we find that the unyielded structure in the current experimental flow carries a memory of how the flow rate is approached. As detailed in \textit{Methods}, the measurements presented in Figs. \ref{fig:figure2} and \ref{fig:figure3}, begin at the lowest flow rate and step upward, holding each rate for ten minutes (a steady average velocity is established in approximately five minutes; see SI Fig 7) and stepping up to the subsequent flow rate immediately after, with the recording of data happening in the final $\le 150$ seconds of each step. In Fig. \ref{fig:figure4}a, we show a loop run in the opposite order, starting at the highest flow rate, stepping down (red), then reversing and sweeping back up (black), with the same ten-minute steps and a total loop time of 7800~s. On the downward sweep, the non-monotonic trend in $\phi$ and $\langle v'\rangle/\langle v\rangle$ seen in Fig. \ref{fig:figure3} disappears, recovering only partially on the way back up. Crucially, the two quantities behave differently; the amplitude of the velocity fluctuations, $\langle v'\rangle/\langle v\rangle$, nearly overlaps in both directions, while $\phi$ shows clear hysteresis. These results indicate the history dependence resides in the unyielded structure. 

To probe the instability dynamically, we repeat the flow-rate loop at progressively shorter step times, down to one-eighth (1/8) of the steady-state value. The faster loops show pronounced dynamical hysteresis, with the downward and upward sweeps separating beyond their error bars (Fig.~\ref{fig:figure4}b). When plotted against the measured average velocity $\langle v \rangle$, we find that all loops collapse onto the same curves except the fastest (975~s, open symbols), as shown in Fig.~\ref{fig:figure4}C. All the data, however, collapse into a single master curve when $\langle v'\rangle/\langle v \rangle$ is plotted against $\phi$ (Fig.~\ref{fig:figure4}D); all conditions follow $\langle v'\rangle/\langle v\rangle \sim \phi^{0.3}$. We note that the fitted exponent is insensitive to the region of interest used to compute the area fraction and to the velocity threshold, within reasonable ranges (\textit{Methods}). The contrast between Figs.~\ref{fig:figure4}c and d separates the two timescales in the problem. At the fastest loop rate, the step time (75~s) is too short for $\phi$ to reach its steady-state value, so the imposed condition (whether expressed as $Bi$ or as $\langle v\rangle$) no longer determines how much unyielded material is present, while the measured $\phi$ still does. This indicates that (i) the unyielded fraction equilibrates slowly, on a timescale between roughly one and ten minutes, and that (ii) the instability responds to $\phi$ quickly. 

\begin{figure}
    \centering
    \includegraphics[width=0.85\linewidth]{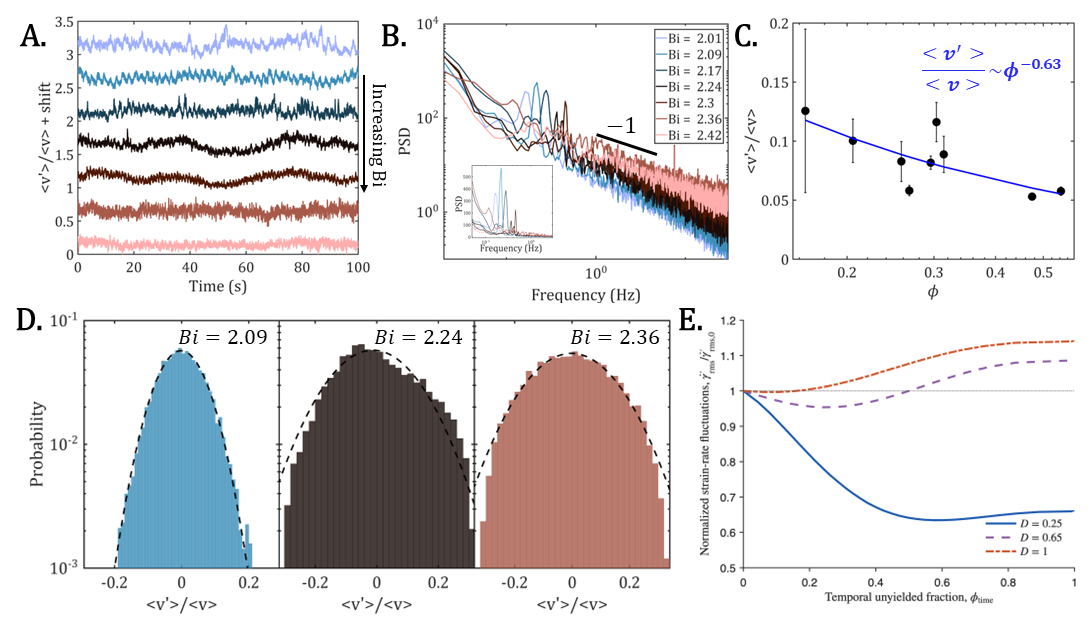}
    \caption{Elasto-plastic turbulence in natural kaolinite suspensions. A. Temporal fluctuations of velocity fields $4D$ downstream of cylinder. B. Temporal spectra of fluctuations. Inset shows low frequency peaks on linear y-scale. Spectra are averages from 2-3 replicates per condition. C.  Scaling of velocity fluctuations with unyielded fraction. D. Sample velocity distributions from data shown in A, with single Gaussian fits overlaid. E. Stress-element analysis (see SI) showing normalized rms strain-rate fluctuations $\dot\gamma'_{\mathrm{rms}}/\dot\gamma'_{\mathrm{rms},0}$ as a function of temporal unyielded volume fraction $\phi_{\mathrm{time}}$, for $\omega\lambda=0.25$, $0.65$, and $1.0$. Here, $\omega$ is the forcing frequency and $\lambda$ is fluid relaxation time. Negative and positive slopes are obtained for weak ($\omega\lambda=0.25$) and strong ($\omega\lambda=1.0$) forcing, mimicking the response of clay and Carbopol, respectively.}
    \label{fig:figure5}
\end{figure}

\section*{Plastic Turbulence in Clay Suspensions }

To test the generality of our experimental results, we repeat the steady-state experiments on the same flow around a cylinder geometry using clay suspensions (Fig. \ref{fig:figure5}). We use an aqueous suspension of natural kaolinite clay with a volume fraction of approximately 0.18, which is known to produce a percolated sample with a pronounced yield-stress; we note that clay samples were also used in Bingham's original yield-stress investigation \cite{bingham1917investigation}. The kaolinite sample displays a yield stress of approximately 3 Pa, roughly matching that of the Carbopol solution (3.7 Pa). See SI Figure 2 for full rheological characterization. Due to sample opacity, the imaging plane is close to the bottom wall. However, particle velocimetry methods are still possible up to $\sim 10\mu m$ above the surface. Our results show signatures similar to those of the EPT state in Carbopol. For instance, we find the emergence of aperiodic velocity fluctuations with non-Gaussian weakly bimodal statistics (Fig. \ref{fig:figure5}a,d); the fluctuations begin to decay around $Bi = 2.4$, returning to a Gaussian distribution. These fluctuations excite a broad range of temporal frequencies (Fig.~\ref{fig:figure5}b). Figure~\ref{fig:figure5}c shows the fluctuation amplitude as a function of the time-averaged unyielded fraction, $\phi$. In contrast to Carbopol, where fluctuations grow with $\phi$ (see Fig.~\ref{fig:figure4}D), in the clay they decrease, following $\langle v'\rangle/\langle v\rangle \sim \phi^{-0.63}$ over $0.15 \lesssim \phi \lesssim 0.67$, a range that overlaps the Carbopol data. Below, we discuss the likely origin of this difference. 

We believe that the instabilities observed in the kaolinite suspensions are associated with a new turbulent state. For all clay experiments, the Reynolds number is below $10^{-3}$, so inertia plays no role, and the first normal stress difference above yield is below our measurement resolution, indicating $Wi \ll 1$. These instabilities, therefore, do not originate in the elasticity of the liquid phase; the relevant elasticity resides in the solid (unyielded) phase, where it is set by $G'$ rather than by $N_1$. We refer to this limit as plastic turbulence, by analogy with elastic turbulence. As in that case, the name identifies the nonlinearity that sustains the state rather than the only material property involved; elasticity remains essential, but it resides in the unyielded solid rather than in the flowing liquid. In this plastic turbulent state, the opposite dependence of the fluctuation amplitude on $\phi$ in Carbopol (Fig.~\ref{fig:figure4}d) and clay (Fig.~\ref{fig:figure5}c) does not imply a different mechanism. Rather, we identify two regimes of the same instability. In the clay, elasticity resides primarily in the unyielded structure, whereas in Carbopol, with $Wi$ up to $\approx 1.5$, both the unyielded structure and the yielded fluid are elastic. A minimal scalar model reproduces this reversal (Fig.~\ref{fig:figure5}e; see Supplementary Information). In the model, we drive a single Saramito element with an oscillatory stress and vary the unyielded fraction $\phi$ by raising the yield threshold. The response depends on how the yielded phase behaves on the timescale of the fluctuations, set by a Deborah number $De = \omega\lambda$. When the yielded phase is mostly viscous ($De = 0.25$), the strain-rate fluctuations decrease with $\phi$; when elastic and viscous responses are comparable ($De = 1$), they increase, passing through a non-monotonic case in between. These two limits correspond to the two materials investigated here; the clay, whose yielded phase carries little elastic stress, and the Carbopol, for which $Wi \approx 1$. While the model is an idealization, it identifies a constitutive path to the sign change observed in experiments that requires only a change in the elasticity of the yielded phase. Together with the clay experiments, these results indicate that elasticity of the solid phase is the common ingredient of the instability. 

\section*{Summary \& Discussion}
Here, we report the emergence of an elasto-plastic turbulent (EPT) flow state at low Re in experiments. The generality of these results is tested using a model EVP fluid (Carbopol) and a natural clay (kaolinite). In Carbopol solutions, the flow recovers the main EPT signatures predicted by recent simulations in 2D shear flows \cite{abdullah2026emergence}. These include (i) fluctuation amplitude that is non-monotonic in $Bi$, (ii) bimodal and positively skewed velocity statistics, and (iii) broadband velocity spectra. The EPT state arises at $Wi$ below the values required for purely elastic instabilities in this geometry, and its statistics differ from those of elastic turbulence. A key finding is that the unyielded fraction $\phi$ organizes the instability. This flow state arises at $Wi$ below the values required for purely elastic instabilities in this geometry, and its statistics are different from those of elastic turbulence. A key finding is that the unyielded fraction $\phi$ organizes the instability. This is supported by data from all flow histories collapsing onto a single curve (Fig.~\ref{fig:figure4}d). We chose the cylinder geometry because it fixes the location of the unyielded region, but this result suggests that EPT should arise wherever flow conditions promote the growth of unstable unyielded regions. 
The natural clay results show that EPT is not specific to a model fluid and identify a limit of it. We note that the clay has no measurable elasticity in the yielded phase ($Wi \ll 1$), thus the elasticity that sustains the instability must reside in the unyielded solid; we term this limit plastic turbulence. There the fluctuations depend on $\phi$ with the opposite sign (Fig.~\ref{fig:figure5}C), which the scalar element analysis (Fig~\ref{fig:figure5}E attributes to whether elastic stresses survive the deformation timescale in the yielded phase. Of course, there are other differences between the two materials that may also contribute. For example, the clay suspension is below jamming, whereas Carbopol is a dense packing of deformable microgels. Nevertheless, the fact that the EPT state appears in two materials with unrelated microstructures and in a geometry far removed from the simulated shear flow indicates that the phenomenon is robust to those differences.

The agreement between experiment and simulation shows that a minimal constitutive model captures the dynamics of the EPT state. Our data also point to a limitation of such models; they contain no information about the material's history. We find that $\phi$ depends on flow history over minutes, roughly three orders of magnitude longer than the fluid's elastic relaxation time, even though our Carbopol does not exhibit appreciable thixotropy. This memory is not a simple relaxation; extending the step time to 40 minutes does not restore the non-monotonic trend on the downward sweep. These observations suggest that knowledge of material history is necessary to predict the strength of the instability for a given flow condition.

Our results identify a family of inertialess turbulent states ordered by which material nonlinearity sustains them. Elastic turbulence lies at one end, where there is no yield stress and only the liquid is elastic. Plastic turbulence lies at the other, where elasticity survives only in the unyielded solid. The elasto-plastic state we report in Carbopol sits between them. The Saramito model that predicted this state contains two such nonlinearities: (i) the coupling between stress and velocity gradients in the upper-convected derivative, shared with viscoelastic fluids and responsible for elastic turbulence, and (ii) the switch between solid- and liquid-like response at yielding (which has no viscoelastic counterpart). We view these flow states not as three separate phenomena but rather as a continuum, which a simple scalar model element traverses as $De$ is varied (Fig.~\ref{fig:figure5}e). Overall, our results show that material nonlinearities can take the place of inertia in sustaining a turbulent flow state. It is unclear, however, what general property a material nonlinearity must possess to sustain such a state. That this state occurs in kaolinite, the material in which Bingham first identified a yield stress \cite{bingham1917investigation}, suggests that such fluctuations may contribute to mixing and transport in geophysical flows where clays are abundant. 

\section*{Methods}

\paragraph{Sample preparation.} The Carbopol solution is prepared by dissolving $0.15\% $ w/w Carbopol 941 powder (Lubrizol Corp) in DI water, stirred for one hour to disperse, then neutralized using NaOH. Air pockets are removed using a vacuum pump. Solution is allowed to rest for 24 hours to allow for full swelling of microgels. For visualization, a dilute concentration ($<0.1\%$) of $2 \mu m$ red fluorecent polystyrene tracer particles are mixed into the gel.

\paragraph{Clay suspension.} The Kaolinite solution is prepared by mixing 36.8 w/w$\%$ natural Kaolinite (Sigma) in DI water, and allowing to swell for at least one hour. Visualization is performed with the same dilute concentration of $1 \mu m$ red fluorescent polystyrene particles.

\paragraph{Microfluidic device.} The microfluidic channel is a $500 \mu m$ wide, $100 \mu m$ tall channel that contains a single $125 \mu m$ diameter cylinder placed at the channel center at $150 D$ from the inlet and $100 D$ from the outlet. The microfluidic device masters are fabricated using standard soft lithography techniques. Devices are cast using PDMS and bonded to a coverglass using plasma treatment and heating. $1\%$ tween was flowed in immediately prior to experiments to prevent binding of tracer particles to the surfaces.

\paragraph{Velocimetry.} Velocimetry experiments are carried out on an epifluorescence microscope, using a high-speed camera to acquire timeseries videos, up to 250 fps. For measurements of $\phi$, the ROI selected is a $180 \times 125 \mu m$ rectangle in the middle plane of the channel, positioned centered $150 \mu m$ behind the center of the cylinder, as shown in the long rectangle just touching the cylinder in Fig. \ref{fig:figure3}B inset. For velocimetry experiments, the ROI is centered at 4D downstream of the cylinder, in the center of the channel at the midplane. For clay experiments, the z-position is $10 \mu m$ above the surface due to opacity constraints.

\paragraph{Flow control.} We use a programmable Harvard Apparatus 11 Elite pump using the positive displacement function to drive a constant mass flow rate. For Carbopol experiments, we find that on this device it requires 5 mins for a new flow rate to equilibrate to a steady velocity at the cylinder. For steady sweeps, we sequentially program 10 minute steps at a fixed flow rate, and record during the final $ \le 150$ s of the step before the subsequent step begins. For unsteady experiments shown in Fig. \ref{fig:figure4}, we decrease the size of each step by a factor of two from the steady case (7800s) for each dataset shown.

\paragraph{Image analysis.} Temporally resolved Eulerian velocity fields are extracted from raw data using particle image velocimetry (PIV), using custom MATLAB codes to call PIVLab functions \cite{PIVLab-ref}. Image preprocessing consists of background subtraction, contrasting, and CLAHE. The final vector grid resolution is $10 \times 10 \mu m $. Post-processing consists of vector validation by median and outlier filters and re-interpolation, which yields $>93\%$ VDP overall for videos used for subsequent analysis. Custom-written MATLAB scripts are used for further processing and plotting of all PIV data. For velocity fluctuations, we compute the spatial average of the velocity field in the wake for each frame, then take the detrended fluctuation size over the temporal mean to be $<v'>/<v>$. For $\phi$ calculations, we compute the area within each frame where the velocity falls underneath $0.27 \times $ 1 pixel / frame. This ratio is chosen to approach the PIV sub-pixel velocity resolution. We find that $\phi$ values only scales up or down proportionally within the range of $0.15 - 0.4 \times $ 1 pixel / frame, without substantial changes in transient signal properties or trends within data, up to saturation of the ROI at the highest $\phi$ values. This threshold is kept the same across all data in Figs. \ref{fig:figure3} - \ref{fig:figure4}, for the same fps, resolution, and ROI size for all data. Importantly, proportional scaling of $\phi$ due to a change in threshold or change in used area for ROI to compute the fraction would only result in a rescaling of the amplitude of the power-law fits computed in Fig. \ref{fig:figure4}, not the exponents. For clay data, a larger ROI was used for $\phi$ $(315 \times 315 \mu m)$, due to longer unyielded regions appearing behind the cylinder.

\paragraph{Rheology.} For information on rheology measurements, see Supplementary Information.

\section*{Data availability}
The data that support the findings of this study are available from the corresponding author upon reasonable request.

\section*{Code availability}
The analysis code used in this study is available from the corresponding author upon reasonable request.

\bibliographystyle{unsrtnat} 
\bibliography{refs}

\section*{Acknowledgements}
This work was supported by a Penn Presidential Fellowship awarded to R.E.A. We thank Nandish Vora for advice with clay preparation protocols.

\section*{Author contributions}
P.E.A. and B.T. designed the research; R.E.A. performed the experiments and analyzed the data; B.T. performed scalar element simulations; R.E.A., B.T, D.J., and P.E.A. wrote the paper. 

\section*{Competing interests}
The authors declare no competing interests.

\end{document}